\documentclass[11pt,a4paper]{article}
\usepackage[utf8]{inputenc}
\usepackage{amsmath,amssymb,array,graphicx,url}
\newcommand{\citep}[1]{\cite{#1}}
\newcommand{\citet}[1]{\cite{#1}}

\newcolumntype{L}[1]{>{\raggedright\arraybackslash}p{#1}}
\title{Personalizing Synthetic Respondents through External Matching:\\Evidence from Cross-Topic Response Generation}
\author{Kuo LIN$^{1}$, Tangying CHEN$^{2}$, and Yujie LI$^{2,*}$\\[.5em]
\small $^{1}$Division of Global Studies, The Chinese University of Hong Kong, Shenzhen, China\\
\small $^{2}$Division of Computational Social Science, The Chinese University of Hong Kong, Shenzhen, China\\
\small $^{*}$Corresponding author: \texttt{liyujie1@cuhk.edu.cn}}
\date{December 2026}
\begin{document}
\maketitle
\begin{abstract}
Can a person's views about public institutions help a language model
generate answers about that person's life? Standard direct prompting places
known answers inside the target prompt, asking the model to generate and
condition on cross-topic evidence in a single request. We develop
\emph{External Matching}, which decouples candidate generation from
empirical conditioning. For each respondent, a language model generates
twenty hypothetical life histories from their demographic profile and
completes a multi-topic questionnaire under each. Observed answers on known
questions then select and aggregate the closest candidate questionnaires
outside the model. Using DeepSeek and 299 respondents from the 2018 China
World Values Survey, we evaluate eleven cross-topic targets against
withheld human answers. Given the same corruption and democracy
evaluations, External Matching outperforms single-shot direct prompting on
all five personal-life targets (mean Pearson $r = 0.234$ versus $0.148$)
and beats both unconditioned whole-bank aggregation ($0.095$) and
exact-agreement weighting ($0.111$). Although direct prompting yields
smaller code errors on average across these five personal-life items, External Matching better preserves three
well-being regression relationships linking health and household finances
to happiness and life satisfaction---an advantage repeated direct prompting
fails to close. In the reverse direction, External Matching trails Direct
prompting on institutional and science items where candidate banks lack
diversity or couple public judgments tightly to personal narratives,
underscoring both the personalization gains and the diagnostic
inspectability of stored banks.
\end{abstract}

\section{Introduction}

Suppose a social survey records a respondent's views on corruption and
democracy. What can those answers tell us about how satisfied that person
is with life? Large language models (LLMs) can generate survey responses
that appear plausible for a given demographic profile \citep{argyle2023out},
yet demographics alone leave substantial individual variation unexplained. People who share identical age, sex, education, and employment status
often diverge sharply in how they judge public institutions and evaluate
their own well-being. For computational social science, a useful simulation
must capture this within-group heterogeneity \citep{molina2019machine} and
retain substantive covariance among variables so that synthetic responses
remain valid for downstream explanatory analyses
\citep{bisbee2024synthetic,hofman2021integrating}.

Observed attitudes provide individual-level signal about unobserved attitudes beyond
demographics \citep{park2026grounded,hwang2023aligning}. In common survey
settings---such as split-questionnaire designs, panel attrition, or
cross-module imputation---the answers available for a respondent often come
from a different topic than the outcome of interest. Prior research shows
that prompt-based conditioning on prior opinions generalizes more reliably within empirically linked belief clusters than across distinct domains
\citep{chuang2024beyond}. This cross-topic setting raises a core
methodological design question: given the same demographic profile and
observed cross-topic answers, does it matter \emph{how} and \emph{when}
personal evidence enters response generation?

The conventional approach, which we call \emph{Direct} prompting, places
the respondent's demographics and known answers into a single prompt asking
for the target item. Because Direct prompting conditions a single response directly on demographics and cross-topic clues, post-trained models often gravitate toward high-probability demographic averages under cross-domain uncertainty, compressing individual variation.

We examine an alternative design principle: \emph{decoupling the generation
of plausible within-group variation from empirical conditioning}. Our
method, \emph{External Matching}, separates these operations into an
offline generation stage and an external selection stage. First, using only
a respondent's demographic profile and interview date, the LLM generates
twenty hypothetical first-person life histories stratified across four
contrasting life-course framings---smooth, steady, mixed, and frustrated---and
completes a multi-topic questionnaire under each history. These completed
rows form a reusable \emph{personal answer bank} containing joint answers across public evaluations, personal-life attitudes, and broader social judgments. Second, outside the
model, we compute the range-normalized distance between each candidate row
and the respondent's observed answers on the known questions, retain the
nearest candidates (including boundary ties), and take the rounded median
of their stored target responses. To generate a happiness rating, for
example, a respondent's actual corruption and democracy answers select the
closest rows from their bank, and the stored happiness codes in those rows
supply the prediction. The resulting narratives and questionnaires span plausible individual trajectories, while observed attitudes act as an explicit, nearest-neighbor filter outside the model.

External Matching builds on prior work that generates alternatives and uses
observations to select personas \citep{moon2024anthology,bougie2025simuser}
or update weights over a shared persona dictionary
\citep{wang2026personapriors}. By constructing a compact, respondent-specific
bank of jointly completed questionnaires and selecting neighbors via graded
distance, our design lets us reuse the same bank across targets while
directly inspecting which candidate views were available and which
associations drove selection.

We evaluate External Matching against Direct prompting using DeepSeek
(\texttt{deepseek-\allowbreak v4-\allowbreak flash-\allowbreak 0731}) on
299 respondents from the 2018 China World Values Survey
\citep{wvs2022wave7} across eleven target questions. Both
methods receive identical demographics and three cross-topic known answers,
with real target answers withheld for evaluation. Public evaluations
(national corruption, local corruption, and democracy) serve as clues for
five personal-life targets (happiness, health, perceived life control, life
satisfaction, and financial satisfaction), while three life evaluations
(happiness, life satisfaction, and life control) serve as clues for four
public evaluations and two additional social judgments (science/technology
and the death penalty).

Four findings define the study's contribution. First, on all five
personal-life targets, External Matching captures individual differences
more closely than single-shot Direct prompting (mean Pearson $r = 0.234$
versus $0.148$; paired gain $0.086$, 95\% CI $[0.010, 0.163]$) and retains
positive point advantages over three-generation Direct ensembles
($r = 0.182$--$0.185$). Second, MSE decomposition and downstream regressions
reveal a sharp divergence between point accuracy and relational validity:
External Matching incurs larger item-level mean bias and normalized MAE
($0.220$ versus $0.186$), yet recovers greater dispersion on four of five
items and substantially reduces regression attenuation across three
well-being models linking observed health and financial satisfaction to
happiness and life satisfaction. Repeating Direct prompting
barely changes those attenuated slopes, leaving External Matching's
downstream advantage intact. Third, same-bank controls confirm that gains
stem specifically from graded distance selection rather than narrative
generation alone or exact-match weighting ($r = 0.095$ for whole-bank
aggregation; $0.111$ for agreement weighting) and scale monotonically with
candidate bank size. Fourth, the reverse cross-topic direction identifies a
clear boundary condition: predicting six public and social judgments from
life evaluations yields uneven performance, with sharp correlation losses
on local corruption, human rights, and science attitudes. Within-bank
diagnostics locate two underlying features of the candidate banks:
collapsed within-person diversity on institutional items and inflated
cross-topic correlations concentrated (64.1\%--79.3\%) across between-tone
mean differences.

Together, this paper contributes a reusable external conditioning framework
for synthetic respondents, empirical evidence of its value for preserving
substantive regression slopes, and an inspectable diagnostic account of how
candidate-bank priors shape when external matching succeeds or fails.

\section{Related work}
\label{sec:related}

\subsection{Individual heterogeneity in LLM survey simulation}

Language-model simulations have approximated aggregate survey distributions
\citep{argyle2023out}, reproduced experimental patterns
\citep{aher2023using}, and forecast experimental effects
\citep{ashokkumar2026experiments}. Population-alignment methods match
sample-level distributions via psychometric sampling
\citep{hu2025population} or proxy ensembles \citep{wang2026p2p}. Simulating
a particular respondent introduces a stricter requirement: reproducing how
individuals with identical demographics differ from one another. A model
can match marginal opinion frequencies across a sample while misassigning
views across respondents.

Personal information helps resolve this assignment, but its impact depends
on both model training and prompting architecture. Hu and Collier
\citep{hu2024persona} show that demographic attributes explain meaningful
variance in human survey data without automatically producing commensurate
personalization inside an LLM prompt. Grief-Albert et al.\
\citep{griefalbert2026emulate} find that base models often preserve opinion
diversity better in generated individual responses, whereas post-trained
models excel at direct distribution estimation. Beyond demographics,
grounding agents in interviews or prior survey answers substantially
improves held-out prediction \citep{park2026grounded,hwang2023aligning},
yet Chuang et al.\ \citep{chuang2024beyond} demonstrate that opinion
conditioning delivers larger gains within empirically clustered belief
categories than across categories. When available observations come from a
different topical domain, how the simulation integrates those observations
becomes decisive.

\subsection{Where personal evidence enters generation}

Existing methods incorporate respondent-level observations at three
distinct stages of the pipeline (Table~\ref{tab:literature}).

\emph{Context conditioning} supplies observed views directly inside the
target-response prompt or an intermediate narrative/reasoning workflow
\citep{hwang2023aligning,chuang2024beyond}. SimVBG, for instance, converts
survey profiles into narratives and coordinates cognitive, affective, and
behavioral reasoning during generation \citep{du2025simvbg}. Here, the LLM
interprets cross-topic clues on the fly while producing the target answer.

\emph{Persona selection} uses respondent observations to choose a persona
context prior to target generation. Anthology elicits demographic response
profiles for open-ended backstories and pairs virtual personas with human
respondents before administering target items \citep{moon2024anthology}.
SimUSER generates candidate personas per user, scores them against
interaction histories, and conditions subsequent simulation on the selected
persona \citep{bougie2025simuser}.

\emph{External prediction updating} operates directly on stored outputs.
Adaptive Querying with AI Persona Priors elicits offline response distributions over a shared persona dictionary and updates Bayesian weights from observed answers via categorical likelihoods (including a match/mismatch noise model) to form mixture predictions \citep{wang2026personapriors}.

\begin{table}[htbp]
\centering\small
\caption{Where personal information enters synthetic response generation.}
\label{tab:literature}
\begin{tabular}{L{.25\textwidth}L{.33\textwidth}L{.28\textwidth}}
\hline
Approach & Role of personal observations & Source of target response\\\hline
Context conditioning:
opinion prompts / SimVBG
\citep{hwang2023aligning,chuang2024beyond,du2025simvbg}
& Conditions a response prompt, narrative, or reasoning trace directly.
& New response from the language model.\\[.45em]
Persona selection:
Anthology / SimUSER
\citep{moon2024anthology,bougie2025simuser}
& Selects a persona representation prior to target prompting.
& New generation conditioned on the selected persona.\\[.45em]
Prediction updating:
AI persona priors
\citep{wang2026personapriors}
& Updates Bayesian weights over a shared persona dictionary.
& Mixture of stored persona response distributions.\\[.45em]
\textbf{External Matching}
& Selects nearest completed answer sets from a respondent-specific bank.
& Median of stored target answers across selected rows.\\\hline
\end{tabular}
\end{table}

External Matching brings post-generation conditioning to respondent-specific
survey simulation. Rather than relying on a shared global persona
dictionary or re-prompting the model for each new target, it builds a
personal bank of jointly completed questionnaires across contrasting life
courses and selects nearest candidates via graded distance on ordered
scales. Storing completed banks makes the procedure reusable across targets
and enables direct comparison against whole-bank aggregation and
exact-match weighting on identical generated material
(Section~\ref{sec:components}).

\subsection{Predictive accuracy versus explanatory validity in social research}

Hofman et al.\ \citep{hofman2021integrating} distinguish predictive
accuracy from explanatory validity in computational social science. Models specialized to match marginal distributions \citep{cao2025specializing} or minimize item-level code error can still distort bivariate and multivariate relationships \citep{bisbee2024synthetic,xie2026realism}. In particular, when a simulation pulls synthetic outcomes toward demographic averages to reduce point error, it strips away within-group variation linked to unobserved predictors—attenuating regression slopes when those synthetic values replace missing survey outcomes.

Subjective well-being provides a rigorous substantive test of relational
validity. Research in China and cross-national settings consistently links
happiness and life satisfaction to self-rated health, financial
satisfaction, and perceived control over life
\citep{steele2013pursuit,chan2022valuing,oishi1999crosscultural,verme2009freedom}.
Evaluating whether partially replacing observed well-being outcomes with
generated responses preserves these regression slopes connects response
generation to survey imputation \citep{holtdirk2026imputation}. Unlike
in-context imputation that retrieves other respondents' observed outcomes
as examples, External Matching draws solely from each respondent's own
synthetic bank, testing whether cross-topic attitude clues alone can
recover analytically meaningful outcome variation.

\section{External Matching}
\label{sec:method}

\subsection{Decoupling generation from empirical conditioning}

\begin{figure}[htbp]
\centering
\includegraphics[width=\textwidth]{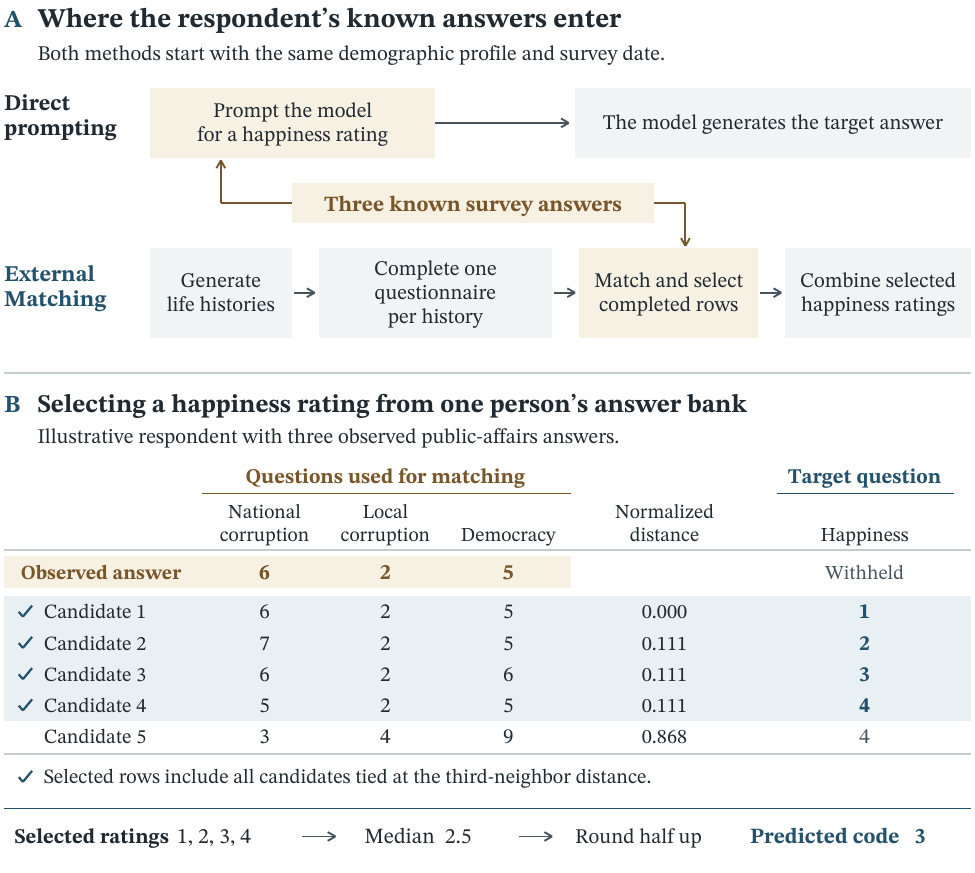}
\caption{Two architectures for using the same personal information.
\emph{Direct} places known answers into the target-response prompt.
\emph{External Matching} first constructs a respondent-specific answer bank
from demographics and alternative life narratives, then applies known
answers outside the model to select matching rows whose stored target
answers are aggregated. The matrix illustrates five synthetic candidates
for a hypothetical respondent across three known questions and one target;
Equations~\ref{eq:distance}--\ref{eq:prediction} define the exact matching
and aggregation rules.}
\label{fig:method}
\end{figure}

Consider a respondent whose evaluations of corruption and democracy are
observed, and whose happiness rating is missing. Direct prompting supplies
the respondent's demographics and known public evaluations in a single
prompt asking for happiness. External Matching separates these operations
into two stages (Figure~\ref{fig:method}). First, using only demographics
and the interview date, the LLM generates multiple hypothetical life
histories and completes the 29-item multi-topic questionnaire under each,
forming a \emph{personal answer bank}. Second, outside the model, the
respondent's observed public evaluations select the candidate questionnaires
closest to those clues, and the selected rows supply the target happiness
response.

\subsection{Constructing a reusable personal answer bank}

External Matching proceeds in four steps:
\begin{enumerate}
\item \textbf{Generate life-course narratives.} Supply the respondent's
demographic profile and interview date to the LLM, enforcing the interview
date as a strict temporal boundary, and generate hypothetical first-person
life histories covering upbringing, education, work, family, and daily life.
\item \textbf{Joint questionnaire completion.} Conditioned on each
narrative alongside the demographic profile and interview date, prompt the
LLM to answer the 29-item questionnaire in a single structured
request. Store each completed response vector as one row in the
respondent's personal answer bank.
\item \textbf{External distance matching.} Compare every candidate row
against the respondent's observed answers on the known questions and retain
the closest candidates, including all boundary ties.
\item \textbf{Target aggregation.} Compute the median of the target item
across retained candidates and round half-up to a valid integer response code.
\end{enumerate}

A key design decision in Step~1 is how to induce structured within-group
heterogeneity without leaking real attitude answers. Rather than drawing
twenty unguided samples from a single prompt---which tend to collapse onto
generic biographies---we stratify narrative generation across four
contrasting life-course framings: \emph{smooth} (overall relatively smooth),
\emph{steady} (ordinary and steady), \emph{mixed} (experiencing ups and
downs), and \emph{frustrated} (experiencing many setbacks). Four requests
generate five distinct first-person narratives per framing (300--500
Chinese characters each), yielding $B = 20$ candidate lives per respondent.
Each narrative then conditions one joint questionnaire request that
explicitly encourages candid views even when negative or mixed (prompt
structure is summarized in Appendix~\ref{app:protocol}; exact Chinese
templates are provided in the replication package).

Joint completion within each candidate row establishes the cross-topic
covariance exploited by external matching: because known and target items
are answered jointly from the same hypothetical life history, proximity on
known public evaluations identifies candidates whose latent circumstances
align with the respondent. Once built, the bank can be reused offline for
any target or clue subset inside the questionnaire without additional
LLM calls, and never borrows observed target answers from other survey
participants.

\subsection{Distance matching and aggregation rules}

Let $i$ index respondents, $b \in \{1,\dots,B\}$ index candidates in
respondent $i$'s bank ($B = 20$), and $j$ index questionnaire items. Write
$a_{ibj}$ for candidate $b$'s generated integer response to item $j$, and
$y_{ij}$ for respondent $i$'s observed answer. Let $O$ denote the set of
three observed clue items and $t \notin O$ the target item. Because survey
scales differ in width (e.g., 4-point versus 10-point scales), we normalize
each item difference by its legal scale width $U_j - L_j$, where $L_j$ and
$U_j$ are the lowest and highest valid response codes. The range-normalized
Euclidean distance between candidate $b$ and respondent $i$'s observed
answers is
\begin{equation}
 d_{ib}(O) = \left[\sum_{j\in O}
 \left(\frac{a_{ibj}-y_{ij}}{U_j-L_j}\right)^2\right]^{1/2}.
 \label{eq:distance}
\end{equation}
A one-code difference therefore counts as one-third of the scale width on a
4-point item and one-ninth on a 10-point item. This metric treats adjacent response codes on a given item as equally spaced and penalizes mismatches gradually across each clue's full range rather than treating all non-exact codes identically.

Let $d_{i,(k)}(O)$ denote the $k$-th smallest distance in the sorted list
of $B$ candidate distances. Our primary specification sets $k=3$---the
smallest odd neighborhood that allows median smoothing rather than
single-neighbor matching---and retains all candidates within that cutoff,
including boundary ties:
\begin{equation}
 \begin{split}
 N_i(O) &= \{b : d_{ib}(O) \leq d_{i,(3)}(O)\},\\
 \widehat y^E_{it} &= \left\lfloor
       \operatorname{median}_{b\in N_i(O)} a_{ibt} + \tfrac{1}{2}
       \right\rfloor,
 \end{split}
 \label{eq:prediction}
\end{equation}
clipped to $[L_t, U_t]$, where $\lfloor x + \tfrac{1}{2}\rfloor$ implements
half-up rounding for half-integer medians (so a median of $2.5$ returns
code $3$, as in Figure~\ref{fig:method}). Retaining ties avoids arbitrary
tie-breaking among equidistant candidates and yields an average of $5.20$
retained rows across the 286 respondents common to all five personal-life
comparisons. Section~\ref{sec:components} evaluates sensitivity across
$k \in \{1,2,3,5,7,10,20\}$ and bank sizes $B \in \{4,8,12,16,20\}$.

\section{Study design}
\label{sec:design}

\subsection{Survey sample and cross-topic design}

Our analysis uses 299 respondents drawn at random without replacement from
the 2018 China survey of the World Values Survey (WVS) Wave 7
($N = 3{,}036$) \citep{wvs2022wave7}, restricted to the 2,992 respondents
(98.6\% of the full sample) with a recorded answer to an initial
eligibility item (Q241). Both External Matching and Direct prompting
receive eight demographic and contextual fields: sex, age, marital status,
number of children, education, employment status, occupation group, and
interview date.

Our primary benchmark evaluates eleven WVS items spanning three substantive
domains: five personal-life evaluations, four public evaluations, and two
additional social judgments regarding science and the death penalty
(Table~\ref{tab:contexts}). Each target is paired with three observed clues
from a separate domain: public evaluations (national corruption, local
corruption, and perceived democracy) inform the five personal-life targets,
while three personal-life evaluations (happiness, life satisfaction, and
perceived life control) inform the remaining six targets. An item serves as
an observed clue only when a question from another domain is the target.
Counting targets and clues together gives eight distinct items in the
first direction and nine in the reverse direction. All six clues also
serve as targets, so the two directions together use eleven distinct items.

\begin{table}[htbp]
\centering\small
\caption{Target questions and cross-topic known answers. Both External
Matching and Direct prompting receive identical demographic profiles and
known answers for every target.}
\label{tab:contexts}
\begin{tabular}{L{.20\textwidth}L{.38\textwidth}L{.32\textwidth}}
\hline
Target domain & Target questions (scale) & Known answers (clues)\\\hline
Personal life (5) & Happiness Q46 (1--4), health Q47 (1--5), life control Q48 (1--10),
life satisfaction Q49 (1--10), financial satisfaction Q50 (1--10)
& \textbf{Public evaluations:} national corruption Q112 (1--10), local corruption Q115 (1--4),
democracy Q251 (1--10)\\[.6em]
Public evaluations (4) & National corruption Q112 (1--10), local corruption Q115 (1--4),
democracy Q251 (1--10), respect for human rights Q253 (1--4)
& \textbf{Life evaluations:} happiness Q46 (1--4), life satisfaction Q49 (1--10),
life control Q48 (1--10)\\[.6em]
Other judgments (2) & Science/technology Q163 (1--10), death penalty Q195 (1--10)
& Same life evaluations as above.\\\hline
\end{tabular}
\par\vspace{.35em}\begin{minipage}{.97\textwidth}\footnotesize
On the six reverse-direction targets, higher codes indicate more widespread
national corruption (Q112), more local officials involved in corruption
(Q115), greater perceived democracy (Q251), less respect for human rights
(Q253), a more favorable assessment of science and technology (Q163), and
greater acceptance of the death penalty (Q195).\end{minipage}
\end{table}

\subsection{Model configuration and comparators}

All generations use DeepSeek (\texttt{deepseek-\allowbreak v4-\allowbreak flash-\allowbreak 0731}) via the
Beijing DashScope endpoint with extended reasoning enabled
(\texttt{reasoning\_effort=high}) and Chinese prompts
(Appendix~\ref{app:protocol}). We compare External Matching against four
structured comparators, with all clue-using methods receiving identical
observed answers:
\begin{itemize}
\item \textbf{Single Direct:} A single LLM request supplying the
respondent's demographic profile, interview date, three observed
cross-topic answers, and the target question with its response options.
\item \textbf{Repeated Direct (3-generation ensembles):} To test whether
External Matching's gains merely reflect multi-sample variance reduction,
we also evaluate three independent valid Direct generations per
respondent--target pair, aggregated via their median (\emph{Direct
3-median}) and half-up rounded mean (\emph{Direct 3-mean}).
\item \textbf{Whole-bank median:} The half-up median across all 20
candidates in the respondent's bank without using observed clues, isolating
the contribution of empirical selection from narrative bank construction.
\item \textbf{Agreement weighting:} A same-bank exact-match reweighting
control adapted from the categorical-noise model of Wang et al.\
\citep{wang2026personapriors}, which assigns each candidate likelihood
$1-\epsilon$ for an exact clue match and $\epsilon/(K_j - 1)$ for a
mismatch ($\epsilon = 0.1$; sensitivity check at $\epsilon = 0.3$) over the
same 20-candidate bank (Appendix~\ref{app:protocol}).
\end{itemize}

Constructing a personal bank requires 24 API requests per respondent (four
narrative calls plus twenty joint-questionnaire calls), after which
matching runs offline for all eleven evaluation targets. Direct prompting requires
one call per respondent--target--clue query (three calls for repeated
Direct). The design therefore compares two strategies for integrating the
same personal observations, with External Matching's upfront bank cost
amortizable across targets and clue subsets.

\subsection{Evaluation metrics and statistical inference}

Because social survey analysis depends on individual differentiation,
distributional fidelity, and relational validity, we evaluate generated
responses along three dimensions:
\begin{enumerate}
\item \textbf{Individual-level correspondence:} Pearson correlation ($r$)
between generated and withheld human answers across respondents within each
question (primary metric), alongside Spearman rank correlation ($\rho$).
\item \textbf{Dispersion, bias, and point error:} Cross-respondent standard
deviation (SD) relative to observed human SD, signed mean bias
($\bar{\hat y} - \bar y$), mean absolute error (MAE), and root mean squared
error (RMSE). Cross-question error summaries normalize each item's MAE and
RMSE by its legal scale width $U_t - L_t$ (nMAE, nRMSE) before taking
unweighted item averages.
\item \textbf{Downstream relational validity:} Deviation of regression
slopes from complete-observed-sample estimates when generated outcomes
partially replace observed outcomes while focal predictors and demographic
controls remain observed (Section~\ref{sec:regression}).
\end{enumerate}

Per-target evaluation uses the fixed complete-case evaluation sample for
each item ($N = 286$--$297$ across the eleven targets), held identical
across all comparators. Uncertainty intervals use 2,000 paired
respondent-bootstrap draws shared across methods and targets (fixed seed
\texttt{20260925}). A correlation is undefined when either vector is
constant; we report a paired 95\% percentile interval only when both point
estimates and all 2,000 bootstrap differences are finite, leaving the point
estimate intact when an individual replicate becomes constant.

\section{Cross-topic personalization: External Matching versus Direct prompting}
\label{sec:results}

\subsection{Personal-life evaluations from public-affairs clues}

\begin{figure}[htbp]
\centering
\includegraphics[width=\textwidth]{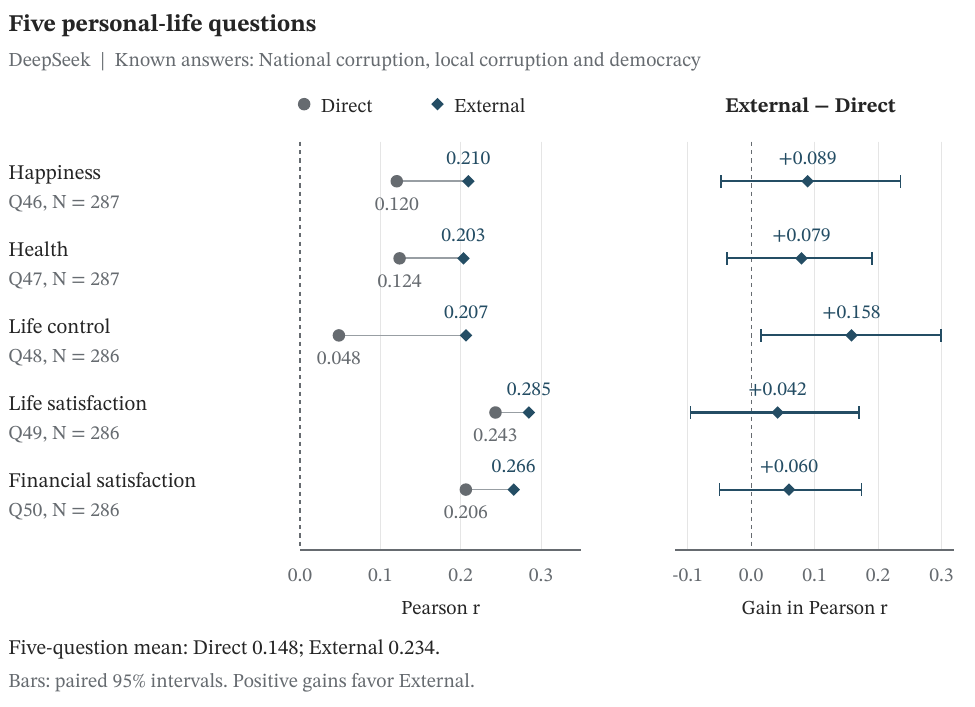}
\caption{Generating five personal-life evaluations from public-affairs
clues (national corruption, local corruption, and democracy) with DeepSeek.
Left: respondent-level Pearson correlations for Direct and External
Matching. Right: paired External-minus-Direct gains with 95\%
respondent-bootstrap intervals.}
\label{fig:personal}
\end{figure}

When both methods receive the same three public evaluations---national
corruption, local corruption, and perceived democracy---External Matching
achieves higher Pearson correlation than single-shot Direct prompting on
all five personal-life targets (Figure~\ref{fig:personal}). Five-question
mean Pearson rises from $0.148$ under Direct to $0.234$ under External
Matching, a paired gain of $0.086$ (95\% CI $[0.010, 0.163]$); mean
Spearman rises similarly from $0.149$ to $0.227$ (paired gain $0.078$,
$[0.009, 0.149]$). Perceived control over life registers the largest single
improvement, increasing from $0.048$ to $0.207$ ($+0.158$, $[0.015, 0.299]$),
followed by happiness ($0.120$ to $0.210$, $+0.089$), self-rated health
($0.124$ to $0.203$, $+0.079$), financial satisfaction ($0.206$ to $0.266$,
$+0.060$), and life satisfaction ($0.243$ to $0.285$, $+0.042$).

Does repeating Direct prompting close this gap? Table~\ref{tab:dispersion}
shows that aggregating three independent Direct responses raises five-item
mean Pearson from $0.148$ to $0.182$ (3-median) and $0.185$ (3-mean), while
slightly lowering nMAE ($0.181$ versus $0.186$). External Matching still
exceeds both three-generation Direct ensembles on every point estimate
(five-item mean gain $+0.052$, 95\% CI $[-0.032, 0.133]$ over 3-median;
$+0.049$, $[-0.038, 0.134]$ over 3-mean), with happiness nearly tied
($0.210$ versus $0.209$) and sizable point advantages persisting on life
control ($+0.119$), financial satisfaction ($+0.072$), and life
satisfaction ($+0.052$). Repeating Direct thus narrows the item-level
correlation gap without eliminating it.

\begin{table}[htbp]
\centering\footnotesize
\setlength{\tabcolsep}{4.5pt}
\caption{Correspondence, dispersion, mean bias, and point error across the
five personal-life targets (DeepSeek, public-evaluation clues).}
\label{tab:dispersion}
\begin{tabular}{L{.23\textwidth}rrrrrrr}
\hline
& \multicolumn{3}{c}{Pearson $r$} & \multicolumn{2}{c}{SD share (\%)} & \multicolumn{2}{c}{Mean bias}\\
\cline{2-4}\cline{5-6}\cline{7-8}
Target ($N$) & Direct1 & Direct3 & External & Direct1 & External & Direct1 & External\\\hline
Happiness Q46 (287) & 0.120 & 0.209 & \textbf{0.210} & 47.1 & 70.4 & $+0.080$ & $+0.310$\\
Health Q47 (287) & 0.124 & 0.188 & \textbf{0.203} & 67.6 & 56.2 & $+0.328$ & $+0.735$\\
Life control Q48 (286) & 0.048 & 0.087 & \textbf{0.207} & 63.2 & 73.2 & $+0.196$ & $-1.119$\\
Life satisf.\ Q49 (286) & 0.243 & 0.233 & \textbf{0.285} & 57.2 & 74.4 & $+0.035$ & $-1.035$\\
Fin.\ satisf.\ Q50 (286) & 0.206 & 0.194 & \textbf{0.266} & 56.8 & 68.1 & $-0.629$ & $-1.787$\\\hline
5-item mean ($r$) & 0.148 & 0.182 & \textbf{0.234} & -- & -- & -- & --\\
5-item mean nMAE & 0.186 & 0.181 & 0.220 & -- & -- & -- & --\\
5-item mean nRMSE & 0.258 & 0.252 & 0.292 & -- & -- & -- & --\\\hline
\end{tabular}
\par\vspace{.35em}\begin{minipage}{.97\textwidth}\footnotesize Direct1 is the first valid Direct generation; Direct3 is the median of three independent Direct generations (rounded 3-mean gives mean $r = 0.185$, nMAE $= 0.181$, and nRMSE $= 0.252$). SD share is predicted SD divided by observed human SD across respondents; mean bias is predicted minus observed mean in original scale units. Higher Q46 and Q47 codes denote less happiness and worse health; higher Q48--Q50 codes denote greater control and satisfaction. Human SDs are $0.681$ (Q46), $0.925$ (Q47), $2.093$ (Q48), $2.110$ (Q49), and $2.220$ (Q50).\end{minipage}
\end{table}

Crucially, External Matching's higher correlations coincide with larger
item-level response errors: five-question mean nMAE is $0.220$ versus
$0.186$ for single Direct (paired difference $+0.034$, $[0.020, 0.047]$),
and nRMSE is $0.292$ versus $0.258$. Both methods compress observed human
dispersion (Table~\ref{tab:dispersion}). Direct retains 47.1\% to 67.6\%
of human SD and has smaller absolute mean bias on all five items. Its mean
is close to the observed mean on happiness, life control, and life
satisfaction, with larger deviations on health ($+0.328$) and financial
satisfaction ($-0.629$). External Matching recovers more of the human
spread on four of five targets (68.1\% to 74.4\% of human SD; health is the
sole exception at 56.2\%), while shifting all five means systematically
toward less favorable evaluations (life satisfaction mean $6.227$, bias
$-1.035$). Observed means fall on the favorable side of each scale, whereas
the banks allocate equal numbers of candidates to four narrative tones.
Of the 286 respondents common to all five items, 193 reported high national
corruption. Their selections more often favored frustrated narratives,
which had the largest share overall (29.8\% with equal respondent weight,
Table~\ref{tab:tone-selection}), a pattern consistent with the less
favorable predictions.

Life satisfaction illustrates how both the mean shift and the recovered
spread contribute to squared error. With $\sigma_{\hat y}$ and $\sigma_y$
denoting the predicted and observed SDs computed over the empirical
distribution, and $r$ their correlation,
\[
  \mathrm{MSE}=(\bar{\hat y}-\bar y)^2+
  (\sigma_{\hat y}-\sigma_y)^2+2\sigma_{\hat y}\sigma_y(1-r).
\]
External Matching has greater squared bias ($1.071$ versus $0.001$ for
Direct) and a smaller penalty for mismatched SDs ($0.291$ versus $0.812$).
Its predictions vary more across people, but the correlation rises only
from $0.243$ to $0.285$. The third term therefore increases from $3.844$
under Direct to $4.721$ under External Matching. Together the three terms
give an MSE of $4.657$ for Direct and $6.084$ for External Matching (up to rounding).

\subsection{Public evaluations and other social judgments}

\begin{figure}[htbp]
\centering
\includegraphics[width=\textwidth]{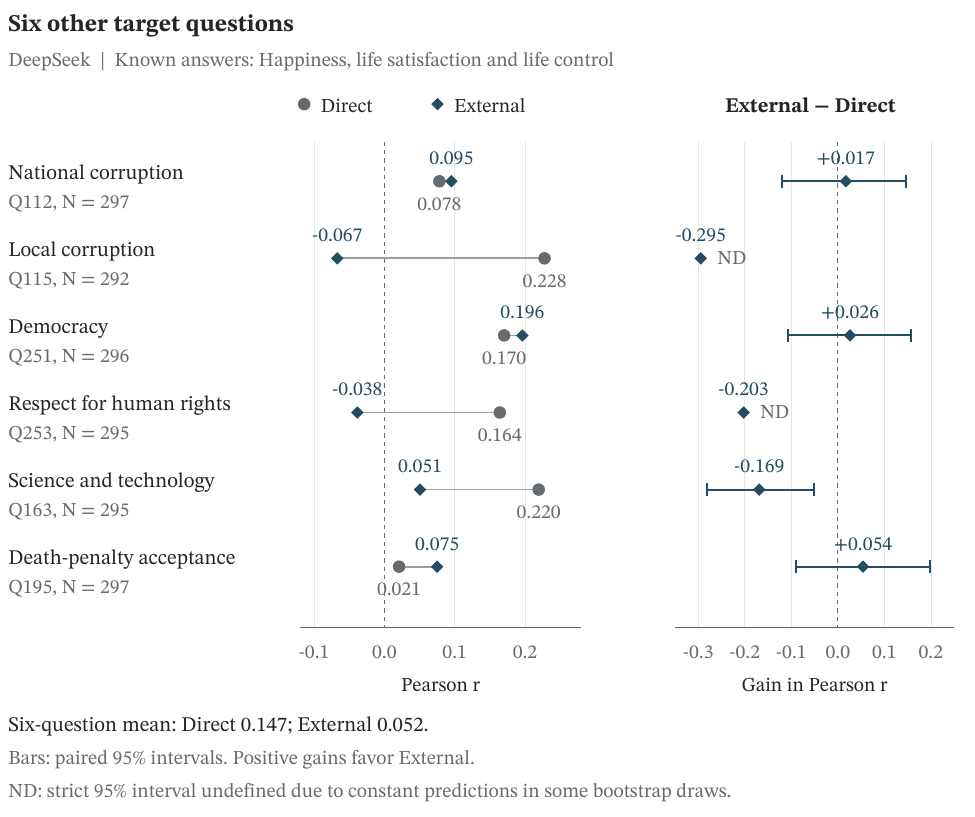}
\caption{Generating six public-evaluation and social-judgment targets from
personal-life clues (happiness, life satisfaction, and life control) with
DeepSeek. Left: respondent-level Pearson correlations for Direct and
External Matching. Right: paired External-minus-Direct gains with 95\%
respondent-bootstrap intervals where all 2,000 draws are defined (ND
denotes undefined intervals due to constant predictions in some replicates:
1,885 and 1,996 finite draws for local corruption and human rights,
respectively).}
\label{fig:cases}
\end{figure}

We next reverse the cross-topic direction, supplying three personal-life
evaluations (happiness, life satisfaction, and life control) to generate
four public evaluations and two broader social judgments
(Figure~\ref{fig:cases}). Results diverge sharply across targets. External
Matching achieves modest positive point gains over single Direct on
national corruption ($0.095$ versus $0.078$, $+0.017$, $[-0.121, 0.146]$),
democracy ($0.196$ versus $0.170$, $+0.026$, $[-0.108, 0.157]$), and
death-penalty acceptance ($0.075$ versus $0.021$, $+0.054$, $[-0.090, 0.198]$),
although three-generation Direct overtakes External on democracy ($r = 0.202$).
On the other three targets, External Matching falls well below Direct:
local corruption ($-0.067$ versus $0.228$, $-0.295$), respect for human
rights ($-0.038$ versus $0.164$, $-0.203$), and science/technology ($0.051$
versus $0.220$, $-0.169$, $[-0.281, -0.052]$). On local corruption and
human rights, External predictions are sufficiently concentrated that a
minority of bootstrap draws become constant ($1{,}885$ and $1{,}996$ finite
draws out of $2{,}000$), leaving their strict bootstrap intervals undefined.

Across all eleven targets, External Matching beats single Direct on eight
point estimates, but the three large reverse-direction deficits pull its
unweighted eleven-target mean slightly below Direct ($0.135$ versus $0.148$;
six-target reverse mean $0.052$ versus $0.147$). Notably, the point-error
pattern also reverses in this six-target panel: External Matching yields
\emph{smaller} normalized MAE and RMSE than Direct on five of six items
(six-item mean nMAE $0.210$ versus $0.236$, paired difference $-0.027$,
$[-0.036, -0.017]$; local corruption is the sole exception). As
Section~\ref{sec:components} demonstrates, this mirror-image pattern
coincides with restricted dispersion in the candidate banks. Across the
six targets, External SD ranges from 17.7\% to 28.6\% of human SD.
Direct retains 83.2\% on Q112, 64.2\% on Q115, 88.9\% on Q251, 103.2\%
on Q253, and 101.3\% on Q163. On death-penalty acceptance (Q195), Direct
also compresses dispersion sharply, retaining 28.4\% of human SD.

\section{Mechanisms, sensitivity, and boundary diagnostics}
\label{sec:components}

Holding the personal answer banks fixed allows us to dissect why External
Matching succeeds on personal-life evaluations, how sensitive it is to
design parameters, and what drives its failure on reverse-direction public
targets.

\subsection{What empirical selection adds to a personal answer bank}

\begin{figure}[htbp]
\centering
\includegraphics[width=\textwidth]{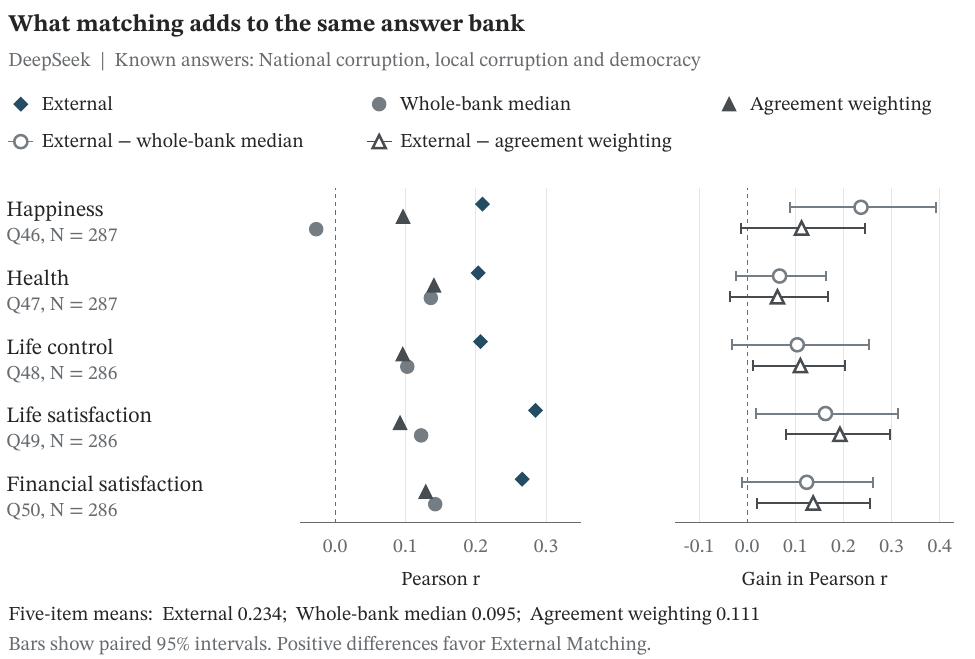}
\caption{Three uses of the identical DeepSeek answer banks on the five
personal-life targets: unconditioned whole-bank median, exact-match
agreement weighting ($\epsilon = 0.1$), and distance-based External
Matching. Paired 95\% intervals use 2,000 shared respondent-bootstrap draws.}
\label{fig:bankgain}
\end{figure}

Comparing External Matching against two same-bank controls on the five
personal-life targets isolates the value of distance-based selection
(Figure~\ref{fig:bankgain}). Ignoring observed clues altogether
(\emph{Whole-bank median}) reduces five-item mean Pearson from $0.234$ to
$0.095$ (paired gain from matching: $+0.139$, 95\% CI $[0.054, 0.224]$;
mean Spearman rises from $0.076$ to $0.227$). Every personal-life item
improves, led by happiness ($+0.236$, $[0.089, 0.392]$) and life
satisfaction ($+0.163$, $[0.019, 0.314]$, where selection alters 54.2\% of
predictions relative to the whole-bank median).

Replacing graded L2 selection with \emph{agreement weighting}
($\epsilon = 0.1$, adapted from \citep{wang2026personapriors}) yields a
five-item mean Pearson of $0.111$---still $0.123$ below External Matching
($[0.051, 0.196]$; at~$\epsilon = 0.3$, weighting drops to $0.100$).
External Matching also beats agreement weighting on response-code error
(nMAE $0.220$ versus $0.247$, paired difference $-0.027$, $[-0.041, -0.015]$;
nRMSE $0.292$ versus $0.321$). Under exact-match weighting, a candidate one
point away on a 10-point scale receives the same mismatch penalty as one at
the opposite extreme; graded distance matching preserves ordinal proximity
while discarding distant candidates.

Table~\ref{tab:tone-selection} shows the behavioral mechanism behind
selection across the 286 respondents common to all five personal-life
targets ($1{,}487$ selected candidate rows including ties). All four
framings contribute substantial shares with equal weight per respondent,
with frustrated narratives most frequent (29.8\%, versus 23.6\% smooth,
23.7\% steady, and 22.9\% mixed). Pooling selected rows gives a near-even
split (24.1\%--25.8\% per tone). Conditioned on observed public clues, tone
selection shifts sharply: respondents reporting higher national corruption
(codes 6--10) draw 37.4\% of their selected candidates from frustrated
narratives versus 14.0\% among those reporting lower corruption (codes
1--5). The same gradient holds for local corruption (45.4\% versus 20.9\%)
and lower perceived democracy (45.8\% versus 26.4\%). External Matching
thus translates observed public-affairs dissatisfaction into a graded shift
across latent life-course trajectories.

\begin{table}[htbp]
\centering\small
\caption{Selected narrative-tone shares by observed public-evaluation
group across the 286 respondents common to all five personal-life targets.}
\label{tab:tone-selection}
\begin{tabular}{L{.39\textwidth}rrrrr}
\hline
Observed clue group & $N$ & Smooth & Steady & Mixed & Frustrated\\\hline
All respondents (equal person weight) & 286 & 23.6\% & 23.7\% & 22.9\% & 29.8\%\\
All selected rows (pooled, 1,487 rows) & 286 & 25.6\% & 24.5\% & 24.1\% & 25.8\%\\\hline
Q112 national corruption: low (1--5) & 93 & 35.8\% & 27.0\% & 23.3\% & 14.0\%\\
Q112 national corruption: high (6--10) & 193 & 17.7\% & 22.1\% & 22.8\% & 37.4\%\\[.25em]
Q115 local corruption: low (1--2) & 182 & 29.5\% & 26.0\% & 23.6\% & 20.9\%\\
Q115 local corruption: high (3--4) & 104 & 13.2\% & 19.7\% & 21.7\% & 45.4\%\\[.25em]
Q251 democracy: low (1--5) & 50 & 13.1\% & 17.1\% & 24.0\% & 45.8\%\\
Q251 democracy: high (6--10) & 236 & 25.8\% & 25.1\% & 22.7\% & 26.4\%\\\hline
\end{tabular}
\par\vspace{.35em}\begin{minipage}{.97\textwidth}\footnotesize Each bank starts with five candidates per tone. Because all five personal-life targets share the same three clues, each respondent's selected rows are counted once. Subgroup rows split each clue at its fixed legal scale midpoint and average individual tone shares equally across respondents.\end{minipage}
\end{table}

\subsection{Sensitivity to neighborhood cutoff and bank size}

\begin{figure}[htbp]
\centering
\includegraphics[width=\textwidth]{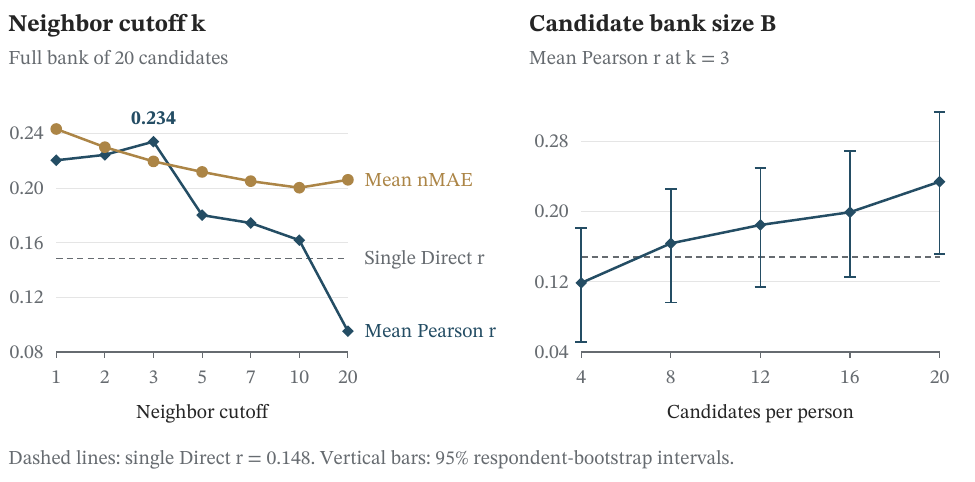}
\caption{Offline hyperparameter sensitivity on the five personal-life
targets (DeepSeek, public-evaluation clues). Left: five-item mean Pearson
$r$ and normalized MAE across neighbor cutoffs $k \in \{1,2,3,5,7,10,20\}$
at full bank size ($B = 20$). Right: five-item mean Pearson $r$ across
tone-balanced bank sizes $B \in \{4,8,12,16,20\}$ at $k = 3$ (averaged over
50 nested subsamples for $B < 20$). Dashed lines mark single Direct ($0.148$).}
\label{fig:sensitivity}
\end{figure}

Two hyperparameters govern External Matching: the neighbor cutoff $k$ and
the candidate bank size $B$. Figure~\ref{fig:sensitivity} evaluates both
offline on the five personal-life targets. Holding $B=20$ fixed, narrow
neighborhoods ($k \in \{1, 2, 3\}$) achieve consistently strong five-item mean
Pearson correlations ($0.220$, $0.224$, and $0.234$), whereas
widening the cutoff beyond three steadily erodes individual differentiation
($0.180$ at $k = 5$, $0.175$ at $k = 7$, $0.162$ at $k = 10$, and $0.095$
at $k = 20$). Normalized MAE falls from $0.243$ at $k = 1$ to $0.220$ at
$k = 3$ and $0.200$ at $k = 10$, then rises slightly to $0.206$
at~$k=20$. The different cutoffs that maximize correlation and minimize
error illustrate a trade-off between respondent discrimination and point
accuracy.

Holding $k = 3$ fixed and subsampling nested, tone-balanced subsets of size
$B \in \{4, 8, 12, 16, 20\}$ (50 random permutations per respondent for
$B < 20$) yields a monotonic rise in five-item mean Pearson from $0.119$
($B = 4$) through $0.164$ ($B = 8$), $0.185$ ($B = 12$), and $0.199$
($B = 16$) to $0.234$ ($B = 20$). Even with only two narratives per tone
($B = 8$), External Matching already surpasses single Direct ($0.148$), and
continued gains through $B = 20$ show that richer candidate coverage
directly strengthens external selection.

\subsection{Diagnosing directional asymmetry and individual cases}

Why does External Matching excel when mapping public evaluations onto
personal life, yet break down on local corruption (Q115), respect for human
rights (Q253), and science/technology (Q163) in the reverse direction?
Within-bank diagnostics pinpoint two distinct structural failure modes
(Table~\ref{tab:reverse-diagnosis}).

\begin{table}[htbp]
\centering\footnotesize
\setlength{\tabcolsep}{4.5pt}
\caption{Candidate diversity and cross-topic correlations with perceived
life control (Q48) for the three reverse-direction failure targets.}
\label{tab:reverse-diagnosis}
\begin{tabular}{L{.25\textwidth}rrrrrr}
\hline
& \multicolumn{3}{c}{Diversity in 299 banks} & \multicolumn{3}{c}{Correlation with life control (Q48)}\\
\cline{2-4}\cline{5-7}
Reverse target & Scaled SD & Codes & Constant & Survey $r$ & Pooled $r$ & Within $r$\\\hline
Local corruption Q115 & 0.079 & 1.75 & 77 & $-0.027$ & $-0.476$ & $-0.470$\\
Human rights Q253 & 0.057 & 1.68 & 126 & $-0.101$ & $-0.252$ & $-0.289$\\
Science/tech.\ Q163 & 0.061 & 2.54 & 9 & $+0.161$ & $+0.601$ & $+0.552$\\\hline
\end{tabular}
\par\vspace{.35em}\begin{minipage}{.97\textwidth}\footnotesize Higher codes indicate greater life control (Q48), more local officials perceived as corrupt (Q115), less respect for human rights (Q253), and a more favorable view of science and technology (Q163). Scaled SD is mean within-bank SD divided by legal scale width (for comparison, the five personal-life targets range from $0.144$ to $0.190$). Codes is mean distinct answers per 20-row bank; Constant counts banks with only one unique value. Survey $r$ uses respondents with both observed items ($293$, $296$, and $296$); Pooled $r$ uses all $5{,}980$ generated rows; Within $r$ averages within-bank correlations across respondents whose banks vary on both items ($222$, $173$, and $290$, respectively).\end{minipage}
\end{table}

First, \emph{candidate diversity collapses on institutional items}. Across
the five personal-life items, mean within-person scaled SD spans
$0.144$--$0.190$, with at most 1 of 299 banks constant. Across the six
reverse targets, scaled SD drops to $0.057$--$0.102$: 77 of 299 banks are
completely constant on local corruption (1.75 distinct codes on average)
and 126 of 299 are constant on human rights (1.68 distinct codes; the
whole-bank median on Q253 is identical for all 295 respondents). Where a
bank offers no variation, external selection cannot personalize the target.

Second, \emph{candidate banks display inflated cross-topic correlations
concentrated across narrative tones}. Science and technology (Q163)
isolates this pattern cleanly: only 9 of 299 banks are constant, yet
External Matching still drops far below Direct ($0.051$ versus $0.220$). In
the observed survey, science attitudes correlate weakly with perceived life
control ($r = 0.161$), whereas inside the generated banks the correlation
reaches $0.601$ pooled ($0.552$ within-person). Similarly, local corruption
and life control are essentially uncorrelated among real respondents
($r = -0.027$), yet tightly coupled inside the banks ($r = -0.476$ pooled;
$-0.470$ within-person). While survey correlations compare distinct
respondents who each supply one answer, within-bank correlations compare
hypothetical alternatives generated for the same person. Decomposing
within-person candidate covariance into between-tone mean differences versus
within-tone residual variation locates where these associations arise
inside the banks: across all nine pairs formed by the three failed reverse
targets and three life clues, \emph{between-tone mean differences account
for 64.1\% to 79.3\% of total within-person covariance}. For Q115--Q48
the between-tone component is $-0.163$ of $-0.205$ (79.3\%); for
Q163--Q48 it is $+0.404$ of $+0.536$ (75.3\%). Both percentages are
computed from unrounded values. The four life-course tones thus organize candidates along a
strong unidimensional valence axis---effective for spanning well-being
heterogeneity, but accompanied by overly strong cross-domain associations
on institutional and scientific judgments.

Two de-identified worked examples (selected via pre-specified contrast
rules in Appendix~\ref{app:protocol}) illustrate both mechanisms at the
individual level:
\begin{itemize}
\item \textbf{Case A (Success on happiness, Q46):} A respondent aged 45 or
older reported elevated national corruption (6--10), elevated local
corruption (3--4), and higher democracy (6--10), with withheld happiness
code $3$ (``not very happy''). Direct predicted $1$ (``very happy'') and
the whole-bank median gave $2$. Within this respondent's bank, smooth,
steady, and mixed candidates all stayed at local corruption code $2$ and
happiness $1$--$2$; only frustrated narratives (e.g., row 16, describing
persistent financial insecurity and working through physical pain) reached
local corruption code $3$. Matching retained mixed row 13 (regaining stable
work after job loss; happiness $2$) and frustrated rows 16 and 18
(happiness $3$ and $4$), whose median of $3$ matched the respondent's
observed answer.
\item \textbf{Case B (Failure on human rights, Q253):} A second respondent
aged 45 or older reported positive personal-life evaluations (happiness
1--2, life satisfaction 6--10, life control 6--10) and observed human-rights
code $2$ (``fairly much respect''). Both Direct and the whole-bank median
correctly returned $2$, and the respondent's bank contained code $2$ across
all four tones. Yet because smooth and mixed narratives paired favorable
personal lives strongly with maximal institutional endorsement, all five
nearest candidates (smooth rows 3--5 and mixed rows 14--15) generated code
$1$ (``a great deal of respect''), pulling External Matching away from the
correct answer.
\end{itemize}

\section{Downstream explanatory validity: Preserving well-being relationships}
\label{sec:regression}

For applied social researchers, the decisive test of synthetic survey
responses is not item-level correlation alone, but whether substituting
generated answers into statistical models preserves substantive
relationships among variables \citep{bisbee2024synthetic,hofman2021integrating}.
We test this using three canonical relationships from subjective well-being
research \citep{steele2013pursuit,chan2022valuing,oishi1999crosscultural}:
(1) self-rated health predicting happiness, (2) self-rated health predicting
life satisfaction, and (3) household financial satisfaction predicting life
satisfaction. Because Sections~5.2 and~6.3 show that candidate diversity
collapses on institutional items under the current life-course framings,
we restrict this downstream relational test to personal-life outcomes
where the candidate banks retain meaningful variation.

In all three models, synthetic well-being outcomes are generated using only
the three public-evaluation clues (national corruption, local corruption,
and democracy); neither the outcome nor its focal explanatory variable
(health or financial satisfaction) appears among the clues. On the shared
283-respondent analysis sample, we randomly mask 50\% of the observed
outcome values across 200 shared replacement draws (with 25\% and 75\%
replacement rates as sensitivity checks), substitute synthetic outcomes
into the masked cells, and regress the completed outcome on the observed
focal predictor alongside age, sex, and education controls. Outcomes and
focal predictors are rescaled to their legal ranges; performance is
measured by the mean absolute deviation of the completed-data focal slope
from the complete-observed-sample reference slope $\beta_{\text{obs}}$
(Appendix~\ref{app:regression}).

\begin{figure}[htbp]
\centering
\includegraphics[width=\textwidth]{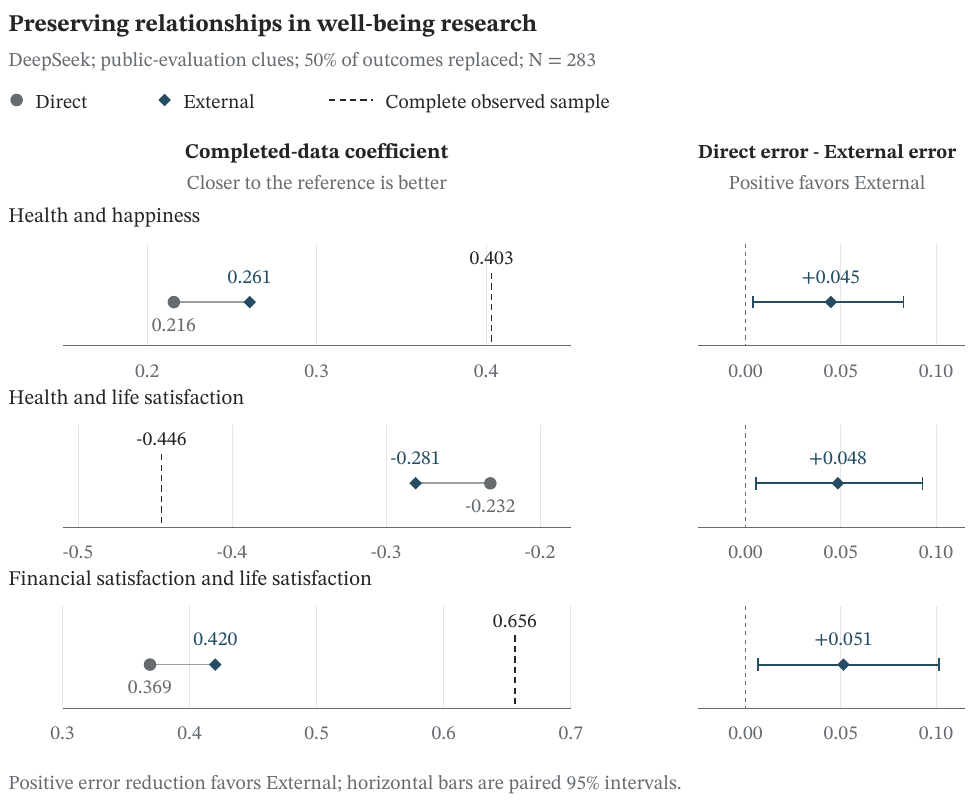}
\caption{Preserving three subjective well-being relationships under 50\%
outcome replacement ($N = 283$, DeepSeek, public-evaluation clues). Left:
mean completed-data slopes over 200 shared replacement masks relative to
complete observed-sample coefficients (dashed lines). Right: reduction in
mean absolute coefficient error (single Direct minus External) with paired
95\% respondent-bootstrap intervals.}
\label{fig:regression}
\end{figure}

External Matching reduces coefficient error across all three well-being
relationships relative to both single-shot Direct prompting and
three-generation Direct ensembles (Figure~\ref{fig:regression} and
Table~\ref{tab:regression-repeat}). Consider self-rated health and life
satisfaction. In complete observed data, worse health strongly predicts
lower life satisfaction ($\beta_{\text{obs}} = -0.446$). Under 50\% outcome
replacement, single Direct attenuates this slope nearly in half to $-0.232$
(mean absolute coefficient error $0.213$), whereas External Matching
recovers a slope of $-0.281$ (error $0.165$, a 22.7\% reduction; paired
error reduction $+0.048$, 95\% CI $[0.006, 0.093]$). Parallel gains emerge
for health predicting happiness ($0.261$ versus $0.216$ against
$\beta_{\text{obs}} = 0.403$; error reduction $+0.045$, $[0.004, 0.083]$)
and financial satisfaction predicting life satisfaction ($0.420$ versus
$0.369$ against $\beta_{\text{obs}} = 0.656$; error reduction $+0.051$,
$[0.006, 0.101]$).

\begin{table}[htbp]
\centering\scriptsize
\setlength{\tabcolsep}{3.5pt}
\caption{Completed-data regression slopes and mean absolute coefficient
error reductions at 50\% outcome replacement ($N = 283$, 200 shared masks,
public-evaluation clues). Positive error reductions favor External Matching.}
\label{tab:regression-repeat}
\begin{tabular}{lrrrrll}
\hline
& \multicolumn{4}{c}{Mean slope ($\beta$)} & \multicolumn{2}{c}{Error reduction [95\% CI]}\\
\cline{2-5}\cline{6-7}
Relationship & Obs. & Direct1 & Direct3 & Ext. & vs.\ Direct1 & vs.\ Direct3\\\hline
Health $\rightarrow$ happiness & $0.403$ & $0.216$ & $0.217$ & $0.261$ & $+0.045\ [0.004, 0.083]$ & $+0.043\ [-0.001, 0.083]$\\
Health $\rightarrow$ life satisf. & $-0.446$ & $-0.232$ & $-0.228$ & $-0.281$ & $+0.048\ [0.006, 0.093]$ & $+0.053\ [0.010, 0.094]$\\
Finances $\rightarrow$ life satisf. & $0.656$ & $0.369$ & $0.375$ & $0.420$ & $+0.051\ [0.006, 0.101]$ & $+0.045\ [0.006, 0.086]$\\\hline
\end{tabular}
\par\vspace{.35em}\begin{minipage}{.97\textwidth}\footnotesize Direct3 is the median of three independent Direct generations (rounded 3-mean yields gains of $+0.043\ [-0.001, 0.083]$, $+0.047\ [0.004, 0.089]$, and $+0.051\ [0.010, 0.094]$). Higher Q46/Q47 codes denote less happiness/worse health; higher Q49/Q50 codes denote greater satisfaction. Paired 95\% CIs use the shared 2,000-draw respondent bootstrap (seed \texttt{20260925}).\end{minipage}
\end{table}

A revealing methodological contrast emerges against repeated Direct
prompting. Whereas averaging three Direct generations narrowed the
item-level correlation gap in Section~\ref{sec:results}, it \emph{fails to
mitigate regression attenuation}: Direct 3-median produces virtually the
same attenuated slopes as single Direct ($0.217$, $-0.228$, and $0.375$).
Consequently, External Matching retains statistically distinguishable error
reductions over Direct 3-median (and Direct 3-mean) on both
life-satisfaction relationships at 50\% replacement ($+0.053$,
$[0.010, 0.094]$ for health; $+0.045$, $[0.006, 0.086]$ for finances), and
positive point gains on health--happiness ($+0.043$, $[-0.001, 0.083]$).
Across replacement rates, all three relationships favor External Matching
at 25\%, 50\%, and 75\% (Table~\ref{tab:core-regression-sensitivity}); at 75\%
replacement, all three paired intervals exclude zero against both single
Direct and Direct 3-median.

Replacing all outcomes shows how much of each relationship survives in
the generated answers themselves. With health, financial satisfaction,
and demographic controls still observed, single Direct gives slopes of
$0.028$ for health predicting happiness, $-0.028$ for health predicting
life satisfaction, and $0.078$ for financial satisfaction predicting life
satisfaction, all close to zero relative to their observed counterparts
($0.403$, $-0.446$, and $0.656$). External Matching retains a larger share
of each relationship ($0.124$, $-0.125$, and $0.180$), although all three
slopes remain attenuated. The partial-replacement results apply to
outcomes missing completely at random. Under missingness that depends on
observed characteristics (missing at random), calibration would need to
account for those characteristics, with slope recovery evaluated under
that missingness pattern.

\section{Discussion and conclusion}
\label{sec:discussion}

\subsection{Point accuracy versus relational validity}

A central lesson of this study is that how personal evidence enters an LLM
simulation governs the statistical properties of the resulting synthetic
data. Consider life satisfaction: Direct prompting reproduced the sample
mean almost exactly ($7.297$ versus $7.262$) and achieved lower item-level
MAE by concentrating predictions near demographic centers, whereas External
Matching shifted the mean downward by about one point while recovering
substantially more of the observed spread. Judged solely on point error,
Direct prompting would appear superior. Yet for social scientific analysis,
item-level accuracy is only one criterion. Across the five personal-life
targets, External Matching delivered two distinct improvements over Direct
prompting: it recovered response dispersion closer to human respondents on
four of five items and distinguished individuals more accurately (higher
Pearson and Spearman correlations) on all five. Because both outcome spread
and individual alignment govern regression slopes, these joint gains
substantially reduced slope attenuation in downstream well-being models---an
attenuation that averaging repeated Direct generations failed to correct.

Decoupling generation from empirical conditioning shifts this trade-off.
By generating diverse life-course narratives offline and letting observed
public evaluations filter the resulting joint questionnaires, External
Matching transfers cross-topic signal into individual variation that
covaries more closely with unobserved circumstances such as health and
household finances. Reproducing a survey mean, distinguishing individuals,
and preserving regression slopes are distinct tests of a simulation
\citep{bisbee2024synthetic,xie2026realism}; synthetic survey methods should
be benchmarked against the relational quantities required by downstream
research, not item-level error alone.

\subsection{Candidate-bank priors and the boundary of directional asymmetry}

External Matching's contrasting performance across cross-topic directions
clarifies a fundamental boundary condition: \emph{external selection is
only as informative as the candidate-bank prior over which it operates}.
When public-affairs clues select among candidates generated under four
personal life-course framings (smooth, steady, mixed, and frustrated),
bank diversity is rich and selection shifts systematically across tones,
producing consistent gains across all five personal-life outcomes and
downstream well-being regressions.

In the reverse direction---predicting public and scientific judgments from
personal-life clues---within-bank diagnostics highlight two compounding
prior distortions rather than cross-topic distance alone. First, candidate
diversity collapses on institutional items (25.8\% of banks are constant on
local corruption and 42.1\% on human rights), echoing evidence that
post-trained LLMs concentrate politically sensitive judgments around narrow
defaults \citep{santurkar2023opinions,griefalbert2026emulate}. Second, even
where candidates vary (as on science/technology), the generated banks
exhibit overly strong synthetic correlations between personal well-being
and societal evaluations, with 64.1\%--79.3\% of within-person candidate
covariance residing across the four tone means. Because Direct prompting
with the exact same DeepSeek model maintained positive correlations on
local corruption ($r = 0.228$), human rights ($r = 0.164$), and science
($r = 0.220$), post-training concentration alone cannot explain External
Matching's drop. Rather, narrative prompts structured around personal
fortune naturally span well-being heterogeneity but yield misaligned
cross-domain priors when extrapolated back to institutional attitudes.

This diagnosis suggests concrete follow-up designs. Holding
respondents, model, and matching rule fixed, researchers can test
candidate-generation framings aligned with the theoretical axes of the
target domain---for example, varying civic, ideological, or
institutional-experience histories when targeting political judgments---and
compare matched base versus post-trained models with item roles swapped
across identical pairs to separate narrative framing from post-training
effects.

\subsection{Implications for survey research and study limitations}

In practical survey workflows, reusable personal answer banks map naturally
onto split-questionnaire designs and multi-item missingness: once twenty
joint candidates are generated for a respondent, researchers can use
observed answers to predict held-out items offline when the narratives cover
the relevant experiences and the bank contains diverse candidate answers to
those items. Moreover, because External Matching delivers stronger
individual correspondence and smaller regression attenuation than Direct
prompting while retaining mean bias and residual slope shrinkage, it is
best deployed not as a stand-alone replacement for human data, but as a
higher-signal synthetic predictor inside formal calibration frameworks such
as prediction-powered inference, survey rectification, and multiple
imputation \citep{angelopoulos2023ppi,krsteski2026valid,rubin1996multiple}.

Several limitations bound our conclusions. First, our evidence rests on a
single model (\texttt{deepseek-\allowbreak v4-\allowbreak flash-\allowbreak 0731}), 299 respondents from the
2018 China WVS, and a fixed three-clue cross-topic schedule; testing
cross-model, cross-national, and multi-clue generalizability remains an
important task for future work. Second, for one respondent and a single
clue schedule, constructing a reusable bank takes 24 requests; repeating
Direct three times on each of eleven targets takes 33. These counts exclude
technical retries. Per-request output ceilings also differ: 10,240 tokens
for a narrative call, 3,584 for a joint questionnaire, and 1,024 for
Direct (Table~\ref{tab:generation-settings}). Request counts alone therefore
do not measure token cost. Third, although
subsampling reveals monotonic gains up to $B = 20$ candidates, we have not
yet mapped where additional candidates saturate match quality. Fourth,
our prompt designs differ in one instruction: the joint-questionnaire
prompt explicitly encourages candid views even when negative or mixed,
whereas Direct prompting does not. While this phrasing may contribute
to the broader spread and downward mean shift observed in the candidate
banks, same-bank controls rule it out as the source of individual-level
personalization: aggregating the exact same banks without matching yields
a five-item mean correlation of only 0.095 (versus 0.234 under External
Matching). Testing matched prompt instructions across both architectures
remains a useful check for future work. Finally,
synthetic answers and candidate life histories are hypothetical
approximations and must remain clearly distinguished from biographical
records or self-reported survey responses.

\subsection{Conclusion}

A respondent's observed views can do more than furnish context for a
prompt: they can select among completed questionnaires already generated for
that individual. Under public-affairs clues, External Matching improved
correspondence across five personal-life evaluations, outperformed
whole-bank and exact-match weighting controls, and better preserved core
well-being regression relationships---even against repeated Direct
prompting. Equally important, storing completed candidate banks allowed us
to inspect which views were available and which cross-topic associations
drove selection, pinpointing why reverse-direction institutional targets
failed. That combination of personalization and inspectability is the core
contribution of External Matching to generative social simulation.

\clearpage
\appendix
\section{Implementation, prompts, and diagnostic protocols}
\label{app:protocol}

\subsection{Generation settings and prompt structure}

Candidate generation uses four Chinese narrative prompts requesting five
first-person life histories each (300--500 Chinese characters per story)
under four explicit life-course framings: \emph{smooth} (overall relatively
smooth), \emph{steady} (ordinary and steady), \emph{mixed} (ups and downs),
and \emph{frustrated} (experiencing many setbacks). Each prompt supplies
the respondent's sex, age, marital status, number of children, education,
occupation group, employment status, and interview date, instructing the
model to treat the interview date as a strict temporal boundary and avoid
literary clich\'es. Missing demographic fields are rendered as unanswered.
No actual attitude responses enter narrative or joint-questionnaire
generation.

Each of the 20 narratives then conditions one structured user request to
complete the 29-item questionnaire as a compact JSON object of legal integer codes,
explicitly instructing the persona to express candid views even when
negative or mixed. The first 28 items appear in ascending WVS item-number
order, beginning with the five personal-life evaluations (Q46--Q50);
the final item asks about the importance of politics (Q4).
Direct prompts consist of a single user message
containing the same demographic profile, interview date, three observed
cross-topic answers with their option definitions, and one target question,
requesting a single integer code. The public protocol package supplies the
exact Chinese wording, response options, and placeholder templates for all
three stages.

All requests use \texttt{deepseek-\allowbreak v4-\allowbreak flash-\allowbreak 0731} via the Beijing DashScope
OpenAI-compatible endpoint with thinking enabled and
\texttt{reasoning\_effort=high} (Table~\ref{tab:generation-settings}).
Explicit \texttt{temperature}, \texttt{top\_p}, \texttt{seed}, and
\texttt{response\_format} fields were omitted from API requests. Technical
retries enforce schema validity (complete legal integer JSON for
joint questionnaires; single legal integer for Direct) without inspecting
predictive accuracy.

\begin{table}[htbp]
\centering\small
\caption{DeepSeek (\texttt{deepseek-\allowbreak v4-\allowbreak flash-\allowbreak 0731}) request settings by
generation stage. Budgets and ceilings are in tokens.}
\label{tab:generation-settings}
\begin{tabular}{lrrr}
\hline
Stage & Temperature & Thinking budget & \texttt{max\_tokens}\\\hline
Narrative (4 calls $\times$ 5 stories) & Omitted & 8,192 & 10,240\\
Joint questionnaire (20 calls per respondent) & Omitted & 3,072 & 3,584\\
Direct (1 call per target; 3 repeats stored) & Omitted & 896 & 1,024\\\hline
\end{tabular}
\end{table}

\subsection{Matching, weighting, and bootstrap specifications}

External Matching computes range-normalized L2 distances
(Equation~\ref{eq:distance}) using only the three observed clue items,
retains every candidate within $d_{i,(3)}(O) + 10^{-12}$, and returns the
half-up median target code (Equation~\ref{eq:prediction}). For agreement
weighting (adapted from \citep{wang2026personapriors}), each candidate
starts with uniform weight and receives likelihood $1-\epsilon$ for each
exact clue match and $\epsilon/(K_j - 1)$ for a mismatch across $K_j$ legal
categories; multiplying and normalizing the three likelihoods produces
candidate weights for a half-up weighted median (primary $\epsilon = 0.1$;
sensitivity $\epsilon = 0.3$). When cumulative weight equals $0.5$ within
$10^{-12}$, we take the midpoint between that support value and the next
distinct positive-weight value before half-up rounding, ensuring equal
weights reproduce the unweighted whole-bank median.

For response benchmarks and hyperparameter sensitivity analyses, 2,000
paired respondent-bootstrap draws over the canonical 299-person cohort
(seed \texttt{20260925}) are restricted to each target's fixed evaluation
sample ($N = 286$--$297$). Under our strict validity rule, an interval is
marked undefined unless the point estimate and all 2,000 draws yield finite
correlations. Bank diversity and within-bank covariance summaries use all
299 banks, keeping each respondent's 20 candidate rows together in every
bootstrap draw; correlations among observed survey items use all
respondents with both items observed.

For bank-size scaling ($B \in \{4,8,12,16,20\}$ at $k = 3$), 50 nested draws
independently permute the five candidates within each of the four tones per
respondent (NumPy \texttt{default\_rng}, seed \texttt{20260925}) and take
the first $B/4$ rows per tone so that tone balance is preserved at every
bank size. Bootstrap intervals hold these 50 subsamples fixed while
resampling respondents.

\subsection{Questionnaire item roles and worked-example selection}

The eleven evaluation targets include all six matching clues
(Table~\ref{tab:contexts}). The three well-being regressions in
Figure~\ref{fig:regression} use four of these items as outcomes or focal
predictors and three others as clues for generating the outcomes.

The two worked examples in Section~\ref{sec:components} were selected
deterministically to illustrate individual-level mechanisms while
preserving respondent privacy. For Case~A (within Q46/Q49), eligible
respondents required External Matching to match the exact observed code,
outperform single Direct, and differ from the whole-bank median; for Case~B
(within Q115/Q253), eligible respondents required Direct to be exact, the
bank to contain the observed code, and selection to increase error over
both Direct and the whole-bank median. Within each pool, we selected the
case maximizing absolute normalized-error contrast relative to Direct among
coarsened profiles shared by at least five respondents in the
corresponding evaluation sample (checked before applying success/failure
filters). Released profiles report only a broad age band (under 45 versus
45 or older), dichotomized clue bands, and the observed target code, with
ties broken by listed target order and canonical cohort order.

\subsection{Data and source availability}

The accompanying replication package contains the manuscript source,
vector figures, Chinese prompt templates, generation settings, aggregate
benchmark and diagnostic tables, and standalone matching, weighting, and
regression code with unit tests. Individual WVS records can be obtained
from the World Values Survey \citep{wvs2022wave7}; raw respondent records,
generated narratives, raw API payloads, and credentials are excluded from
the public package in compliance with survey data terms.

\clearpage
\section{Well-being regression protocol and replacement-rate checks}
\suppressfloats[t]
\label{app:regression}

\begin{table}[htbp]
\centering\small
\caption{Observed-sample slopes used as references for the well-being application.}\label{tab:core-regression}
\begin{tabular}{L{5.0cm}L{5.5cm}rr}
\hline
Outcome & Focal predictor & $N$ & Observed $\beta$\\
\hline
Happiness (Q46) & Health (Q47) & 283 & 0.403 \\[.3em]
Life satisfaction (Q49) & Health (Q47) & 283 & -0.446 \\[.3em]
Life satisfaction (Q49) & Financial satisfaction (Q50) & 283 & 0.656 \\[.3em]
\hline
\end{tabular}
\par\vspace{.4em}\begin{minipage}{.97\textwidth}\footnotesize Outcomes and focal predictors are rescaled by their legal ranges. All regressions control for age, sex, and education using the original response-code directions.\end{minipage}
\end{table}

All three primary well-being regressions (Table~\ref{tab:core-regression})
model a rescaled outcome on a rescaled focal predictor, controlling for age
divided by ten, a female indicator, and education indicators (ISCED 3--4
and 5--8 relative to ISCED 0--2) plus an intercept. Outcomes and focal
predictors are normalized by their legal scale widths. Higher codes on
health (Q47) and happiness (Q46) indicate worse health and less happiness,
respectively; higher codes on life satisfaction (Q49) and financial
satisfaction (Q50) indicate greater satisfaction.

Each regression uses the shared 283-respondent analysis sample with
complete observed covariates, focal predictors, outcomes, and all three
Direct repeats. Only the outcome is replaced by synthetic values;
the focal predictor and demographic controls remain observed, and neither
the outcome nor the focal predictor enters the public-evaluation clue set.

For each outcome-replacement fraction $r$ (25\%, 50\%, or 75\%), we sample
200 sets of exactly $\lfloor rN + 0.5 \rfloor$ respondents ($71$, $142$,
and $212$ of $283$) uniformly without replacement using deterministic
\texttt{SeedSequence} streams (base seed \texttt{20260927}). Both External
Matching and all Direct comparators share identical replacement masks.
At 100\% replacement, we fit the same model once per method using its
generated outcome for every respondent.

Two thousand paired multinomial respondent-bootstrap draws refit both the
complete-observed reference model and each completed-data regression,
retaining every replicated respondent's mask status. Mean absolute
coefficient deviation is averaged across the 200 masks within each draw,
and paired gains subtract External Matching's deviation from the Direct
comparator's deviation. Both Figure~\ref{fig:regression} and
Table~\ref{tab:regression-repeat} use the shared 2,000-draw cohort
bootstrap (seed \texttt{20260925}), restricted to the 283 regression
respondents.

\begin{table}[!htbp]
\centering\footnotesize
\setlength{\tabcolsep}{3pt}
\caption{Coefficient-error reduction relative to single and repeated Direct across outcome-replacement rates.}\label{tab:core-regression-sensitivity}
\begin{tabular}{lrrrrrr}
\hline
& \multicolumn{2}{c}{25\% replacement} & \multicolumn{2}{c}{50\% replacement} &
\multicolumn{2}{c}{75\% replacement [95\% CI]}\\
\cline{2-3}\cline{4-5}\cline{6-7}
Relationship & Direct1 & Direct3 & Direct1 & Direct3 & Direct1 & Direct3\\
\hline
Health--happiness & $+0.023$ & $+0.022$ & $+0.045$ & $+0.043$ & $+0.073\ [0.012, 0.135]$ & $+0.071\ [0.006, 0.135]$\\
Health--life satisfaction & $+0.020$ & $+0.023$ & $+0.048$ & $+0.053$ & $+0.072\ [0.008, 0.138]$ & $+0.077\ [0.016, 0.140]$\\
Finances--life satisfaction & $+0.018$ & $+0.016$ & $+0.051$ & $+0.045$ & $+0.078\ [0.010, 0.157]$ & $+0.068\ [0.007, 0.130]$\\
\hline
\end{tabular}
\par\vspace{.4em}\begin{minipage}{.97\textwidth}\footnotesize Entries give the Direct comparator's mean absolute coefficient error minus External Matching's over 200 shared replacement masks ($N=283$, DeepSeek, public-evaluation clues). Direct1 uses one generation and Direct3 the median of three. Brackets give paired 95\% respondent-bootstrap intervals at 75\% replacement. Positive values favor External Matching.\end{minipage}
\end{table}

\end{document}